\pdfoutput=1
\documentclass[aps,prl,twocolumn,superscriptaddress,floatfix]{revtex4-2}

\usepackage{amsmath}
\usepackage{amssymb}
\usepackage{bm}
\usepackage{graphicx}
\usepackage{microtype}
\usepackage[colorlinks=true,allcolors=blue]{hyperref}

\begin{document}

\title{High-Order Resummation of Hadron Multiplicity through DGLAP--BFKL Mixing}

\author{Zhan Wang}
\email{202531101012@mail.bnu.edu.cn}
\affiliation{Beijing Normal University, Beijing 100875, China}

\begin{abstract}
Hadron multiplicity growth probes soft-gluon coherence in QCD. Using the DGLAP--BFKL mixing of light-ray detectors at
$N=1$, we derive a systematic order counting for the growth rate. Each even logarithmic order requires a single matrix
element beyond the lower-loop generator, extracted from the $x^{-1}$ terms of timelike splitting functions. We obtain
complete N$^4$LL growth rates for a quark current and a scalar gluon source. For the quark current, large corrections to
the gluon-to-quark multiplicity ratio make the N$^4$LL term the largest beyond NLL and reconcile $e^+e^-$ data with
$\alpha_s(m_Z)=0.118$.
\end{abstract}

\maketitle

The mean hadron multiplicity is a fundamental observable of particle production in QCD. Although it is not infrared
and collinear safe, its asymptotic growth is perturbatively calculable: on the growing branch, the nonperturbative
normalization cancels in the logarithmic derivative. Soft-gluon coherence turns the double logarithms near the first
Mellin moment into a series in
$\sqrt{\alpha_s}$~\cite{Mueller:1981ex,Ermolaev:1981cm,Bassetto:1982ma,Dokshitzer:1982fh,Dokshitzer:1982xr,Dokshitzer:1991wu,Khoze:1996dn,Dremin:2000ep}.
For the mean multiplicity $\langle n\rangle_S$ of a source $S$, we define the growth rate as
\begin{equation}
  \Lambda_S\equiv\frac{d\ln\langle n\rangle_S}{d\ln Q}
  =\gamma_0\Bigl(1-\textstyle\sum_{k=1}^{4}a_k^S\gamma_0^k\Bigr)+\mathcal O(\alpha_s^3),
  \label{eq:rate}
\end{equation}
with $\gamma_0=\sqrt{2C_A\alpha_s/\pi}$ and $\alpha_s=\alpha_s(Q)$. Terms through $\gamma_0^{n+1}$ determine the
multiplicity to N$^n$LL accuracy~\cite{Mueller:1982cq,Dokshitzer:1991wu}.

Complete growth rates were long known only through
NNLL~\cite{Mueller:1982cq,Webber:1984jp,Malaza:1984vv,Malaza:1985jd,Dremin:1994bj,Capella:1999ms,Dremin:1999ji,Albino:2011si,Albino:2011cm,Vogt:2011jv,Kom:2012hd,Bolzoni:2013rsa,Perez-Ramos:2013eba,Kniehl:2017fix,Kotikov:2026meu},
and were extended to N$^3$LL by two-loop detector renormalization in a companion paper~\cite{Wang:2026qdx}. The need for the next
logarithmic order to consistently incorporate the cubic correction to the gluon-to-quark multiplicity ratio was already
recognized more than two decades ago~\cite{Dremin:2000ep,Dremin:1999ji}. Going further requires
controlling the singularities of timelike evolution at $N=1$~\cite{Neill:2020bwv,Neill:2020tzl}. Matching hadron-number
flux onto light-ray
detectors~\cite{Basham:1978bw,Hofman:2008ar,Kravchuk:2018htv,Kologlu:2019mfz,Chang:2013rca,Li:2021zcf,Caron-Huot:2022eqs,Homrich:2026hih}
describes these singularities as operator mixing at the intersection of the
DGLAP~\cite{Gribov:1972ri,Altarelli:1977zs,Dokshitzer:1977sg} and BFKL~\cite{Kuraev:1977fs,Balitsky:1978ic}
trajectories~\cite{Jaroszewicz:1982gr,Kotikov:2002ab,Brower:2006ea,Chang:2025zib}. Related studies have determined the
two-loop BFKL detector anomalous dimension and connected this detector to charge--charge
correlations~\cite{Chen:2026rgc,Chen:2026bnv}. At the intersection, the nilpotent tree-level mixing generates the
$\sqrt{\alpha_s}$ expansion and organizes higher logarithmic orders.

In this Letter, we derive the corresponding order counting for physical growth rates, including source matching and
running-coupling effects. Given the $m$-loop generator and $(m-1)$-loop source coefficients, N$^{2m}$LL accuracy
requires only one $(m+1)$-loop matrix element of the generator. Matching to fixed-$N$ $\overline{\rm MS}$ evolution
allows this element to be extracted from the $x^{-1}$ terms of the N$^m$LO timelike splitting functions, up to finite
redefinitions that leave the physical rates invariant. We thus obtain the complete N$^4$LL growth rates for a quark
current and a scalar gluon source. For the quark current, large corrections to the gluon-to-quark ratio make the
N$^4$LL term the largest contribution beyond NLL. This correction brings the description of
$e^+e^-$ multiplicity data into agreement with the world-average coupling
$\alpha_s(m_Z)=0.118$~\cite{ParticleDataGroup:2026mpi}.

\emph{DGLAP--BFKL mixing.}---Following Ref.~\cite{Chang:2025zib}, up to power corrections in $1/Q$, the hadron-number
flux matches onto perturbative light-ray detectors at Lorentz spin $J_L=2-d$, corresponding to $N=1$. The mean
multiplicity factorizes as
\begin{equation}
  \langle n\rangle_S=\bm H_S(\alpha_s)\cdot\bm C(Q),
  \label{eq:matching}
\end{equation}
where $\bm H_S(\alpha_s)$ collects the source-dependent perturbative matching coefficients and $\bm C(Q)$ contains the
universal nonperturbative detector coefficients, whose scale dependence is governed by the evolution generator
$\Gamma_D$.

Near $N=1$, with $\delta\equiv J_L-(2-d)=1-N$, the quark and gluon DGLAP detectors $D_q$ and $D_g$, which scale at tree
level as $\mu_D^\delta$ with the detector scale $\mu_D$, mix with the scale-independent BFKL detector $D_B$. At $\delta=0$, the trajectories intersect
and $D_B$ becomes degenerate with $D_\parallel=C_FD_q+C_AD_g$, satisfying $\langle D_B\rangle=-\pi\langle D_\parallel\rangle$
on color-singlet states. This degeneracy is resolved in the intersection basis $(D_\perp,D_\parallel,D_{\log})$, where
$D_\perp=C_AD_q-C_FD_g$ and $D_{\log}=(D_B+\pi\mu_D^{\delta}D_\parallel)/\delta$ remains finite as $\delta\to0$.

Factoring out $\mu_D^\delta$, the evolution generator with $a=\alpha_s/(4\pi)$ takes the form
\begin{equation}
  \Gamma_D=\delta\,\bm1+\Gamma^{(0)}+\Gamma,
  \quad
  \Gamma^{(0)}=\left(\begin{array}{c|cc}0&0&0\\\hline0&0&0\\0&\pi&-\delta\end{array}\right),
  \label{eq:generator}
\end{equation}
where $\Gamma=\sum_{l\geq1}a^l\Gamma^{(l)}$ is the loop contribution. At $\delta=0$, the $(D_\parallel,D_{\log})$ block
of $\Gamma^{(0)}$ is a nilpotent Jordan block, while in the intersection scheme of Ref.~\cite{Wang:2026qdx} the loop
matrices $\Gamma^{(l)}$ remain regular at $\delta=0$.

The one-loop component $\Gamma^{(1)}_{\parallel\log}=8C_A/\pi$ lifts the nilpotent block to two eigenvalues
$\delta+\gamma_\pm$ with
\begin{equation}
  \gamma_\pm\simeq\frac{-\delta\pm\sqrt{\delta^2+32C_Aa}}{2}.
  \label{eq:leading-sqrt}
\end{equation}
At $\delta=0$, this gives $\gamma_\pm=\pm\sqrt{8C_Aa}=\pm\gamma_0$, reproducing the LL growth rate
$\Lambda_S=\gamma_0$~\cite{Chang:2025zib}. Together with the regular eigenvalue branch generated by
$D_\perp$~\cite{SupplementalMaterial}, the evolution separates into a growing, a decaying, and a slow branch.

\emph{Order counting.}---Beyond LL accuracy, the multiplicity growth rate cannot be obtained from the
eigenvalues of the evolution generator alone. Both the running of the coupling and the $\alpha_s$ dependence of the
source coefficients $\bm H_S$ contribute to the scale derivative of Eq.~\eqref{eq:matching}, so the growth rate is
defined along the growing solution by
\begin{equation}
  \Lambda_S=\frac{d\ln(\bm H_S\cdot\bm C)}{d\ln Q},
  \qquad
  \frac{d\bm C}{d\ln Q}=-\Gamma_D^{\mathsf T}\,\bm C,
  \label{eq:growth}
\end{equation}
with $\Gamma_D$ evaluated at $\delta=0$. Moreover, a finite renormalization $\bm C'=\bm S(a)\bm C$ with
$\bm S(a)=\bm1+\mathcal O(a)$ introduces an inhomogeneous derivative term of order $\beta_0 a^2$ that shifts the
eigenvalues of $\Gamma_D$ beyond order $\alpha_s$~\cite{SupplementalMaterial}. We therefore solve Eq.~\eqref{eq:growth}
order by order in $t\equiv\sqrt{a(Q)}$, with $dt/d\ln Q=-\beta_0t^3-\beta_1t^5+\cdots$, grouping all generator and
source terms at each power of $t$ so that scheme-dependent shifts cancel in $\Lambda_S$.

Expanding Eq.~\eqref{eq:growth} as a series in $t$, where the $t^{n+1}$ term in $\Lambda_S$ contributes at
N$^n$LL, shows that a component $\Gamma^{(l)}_{ij}$ with $i\neq\perp$ first enters at
\begin{equation}
  n=2l-1+w_j-w_i,
  \qquad
  (w_\perp,w_\parallel,w_{\log})=(1,1,0),
  \label{eq:log-order}
\end{equation}
while on the growing branch the $D_\perp$ row $\Gamma^{(l)}_{\perp j}$ enters one order later, at $n=2l-1+w_j$.
Details of this order counting, including the running coupling and the expansion $\bm H_S=\sum_la^l\bm H_S^{(l)}$ of the source coefficients,
are given in the Supplemental Material~\cite{SupplementalMaterial}, and the perturbative contributions entering at each
logarithmic order are summarized in Table~\ref{tab:inputs}.

\begin{table}[t]
  \caption{Logarithmic order at which each perturbative term first enters $\Lambda_S$. Here
  $\Gamma^{(l)}_{i\cdot}=(\Gamma^{(l)}_{i\perp},\Gamma^{(l)}_{i\parallel})$ denotes the DGLAP components of row $i$,
  and $H^{(l)}_{Sq},H^{(l)}_{Sg}$ are the $(D_q,D_g)$ source components. In the running column, ``decoupling'' refers to two- and three-loop $\overline{\rm MS}$ matching of $\alpha_s$ at the
  heavy-quark threshold $\mu=m_h$~\cite{Bernreuther:1981sg,Larin:1994va,Chetyrkin:1997sg} with massless quarks between
  thresholds.}
  \label{tab:inputs}
  \begin{ruledtabular}
    \begin{tabular}{lllll}
      & Generator & Source & Running & Parity\\
      \hline
      N$^3$LL & $\Gamma^{(2)}_{\parallel\cdot}$, $\Gamma^{(2)}_{\perp\log}$, $\Gamma^{(2)}_{\log\log}$ & $H^{(1)}_{Sq}$, $H^{(1)}_{Sg}$ & $\beta_1$ & even\\
      N$^4$LL & $\Gamma^{(2)}_{\perp\cdot}$, $\Gamma^{(2)}_{\log\cdot}$, $\Gamma^{(3)}_{\parallel\log}$ & $H^{(1)}_{S\log}$ & decoupling & odd\\
      N$^5$LL & $\Gamma^{(3)}_{\parallel\cdot}$, $\Gamma^{(3)}_{\perp\log}$, $\Gamma^{(3)}_{\log\log}$ & $H^{(2)}_{Sq}$, $H^{(2)}_{Sg}$ & $\beta_2$ & even\\
      N$^6$LL & $\Gamma^{(3)}_{\perp\cdot}$, $\Gamma^{(3)}_{\log\cdot}$, $\Gamma^{(4)}_{\parallel\log}$ & $H^{(2)}_{S\log}$ & decoupling & odd\\
    \end{tabular}
  \end{ruledtabular}
\end{table}

\begin{table}[b]
  \caption{Logarithmic accuracy reached from the $m$-loop generator and $(m-1)$-loop source coefficients, together with
  the single $(m+1)$-loop matrix element required at the next order.}
  \label{tab:ladder}
  \begin{ruledtabular}
    \begin{tabular}{ccccc}
      $m$ & Through & Next & $(m+1)$-loop & $P^{(m)}|_{x^{-1}}$\\
      \hline
      1 & NLL & NNLL & $\Gamma^{(2)}_{\parallel\log}$ & $P^{(1)}$\\
      2 & N$^3$LL & N$^4$LL & $\Gamma^{(3)}_{\parallel\log}$ & $P^{(2)}$\\
      3 & N$^5$LL & N$^6$LL & $\Gamma^{(4)}_{\parallel\log}$ & $P^{(3)}$\\
    \end{tabular}
  \end{ruledtabular}
\end{table}

\emph{Matching to timelike splitting functions.}---The missing $(m+1)$-loop matrix element
$\Gamma^{(m+1)}_{\parallel\log}$ can be extracted from the known timelike splitting functions by relating the
fixed-order expansion away from the intersection to the detector evolution at $N=1$. Away from the intersection
($\delta^2\gg a$) and at fixed coupling, the eigenvalues of $\Gamma_D$ that vanish as $a\to0$ reduce to those of
$-2P(N)$ at $N=1-\delta$, where $P(N)=\int_0^1dx\,x^{N-1}P(x)=\sum_{m\geq0}a^{m+1}P^{(m)}(N)$, with
Eq.~\eqref{eq:leading-sqrt} expanding as
$\gamma=8C_Aa/\delta-(8C_Aa)^2/\delta^3+\cdots$~\cite{Mueller:1981ex}. Because $\Gamma^{(l)}_{\parallel\log}$
multiplies the tree-level component $\pi$ in Eq.~\eqref{eq:generator}, it enters the $1/\delta$ expansion at order
$a^l$ linearly as a simple pole,
\begin{equation}
  \gamma\big|_{\text{sing}}
  =\sum_{l\geq1}a^l\biggl(\frac{\pi\,\Gamma^{(l)}_{\parallel\log}+c_{l,0}}{\delta}
  +\sum_{k=1}^{2l-2}\frac{c_{l,k}}{\delta^{k+1}}\biggr),
  \label{eq:fixedN-poles}
\end{equation}
where all coefficients $c_{l,k}$ ($k\geq0$) are determined by loop orders below $l$. Under the Mellin transform
at $N=1-\delta$, a small-$x$ term $x^{-1}\ln^kx$ in $P^{(l-1)}$ produces a pole $-k!/\delta^{k+1}$. Matching the
intersection-scheme generator to the fixed-$N$ $\overline{\rm MS}$ scheme via a finite
renormalization~\cite{SupplementalMaterial}, where $\Gamma_{\overline{\rm MS}}|_{qg}=-2P(N)$, thus extracts the
$(m+1)$-loop $D_{\log}$ column $(\Gamma^{(m+1)}_{q\log},\Gamma^{(m+1)}_{g\log})^T$ in the $(D_q,D_g)$ basis from the
$x^{-1}$ terms of $P^{(m)}$ and yields the matrix element in Table~\ref{tab:ladder},
\begin{equation}
  \Gamma^{(m+1)}_{\parallel\log}=C_F\Gamma^{(m+1)}_{q\log}+C_A\Gamma^{(m+1)}_{g\log}.
  \label{eq:all-order-matching}
\end{equation}

At N$^4$LL ($m=2$), the matching relates the $1/\delta$ pole at order $a^3$---twice the $x^{-1}$ coefficient of the NNLO
timelike splitting functions $P^{(2)}$~\cite{Mitov:2006ic,Moch:2007tx,Almasy:2011eq,Chen:2020uvt}---to the generator as
\begin{equation}
  \begin{split}
    \bigl[\Gamma^{(3)}_{\overline{\rm MS}}\big|_{qg}\bigr]_{\delta^{-1}}-R
    ={}&\pi\begin{pmatrix}\Gamma^{(3)}_{q\log}\\\Gamma^{(3)}_{g\log}+\frac{8}{\pi^2}\,\Gamma^{(2)}_{\log\parallel}\end{pmatrix}(C_F,C_A)
    \\
    &+\frac{8}{\pi}\begin{pmatrix}0\\\Gamma^{(2)}_{\log\perp}\end{pmatrix}(C_A,-C_F),
  \end{split}
  \label{eq:pole}
\end{equation}
where $R$ collects all one- and two-loop contributions. Since $(C_F,C_A)$ and $(C_A,-C_F)$ are orthogonal,
Eq.~\eqref{eq:pole} directly determines three combinations,
\begin{equation}
  \Gamma^{(3)}_{q\log},
  \qquad
  \Gamma^{(2)}_{\log\perp},
  \qquad
  \Gamma^{(3)}_{g\log}+\frac{8}{\pi^2}\,\Gamma^{(2)}_{\log\parallel}.
  \label{eq:invariants}
\end{equation}
The remaining freedom is an $\mathcal O(a^2)$ redefinition $D_{\log}\to(1+ca^2)D_{\log}$, which shifts
$\Gamma^{(2)}_{\log\parallel}$ by $\pi c$ and $\Gamma^{(3)}_{g\log}$ by $-8c/\pi$ while leaving Eq.~\eqref{eq:invariants}
and the physical growth rates invariant. Combining Eq.~\eqref{eq:invariants} with $\Gamma^{(2)}_{\log\parallel}$ from
the two-loop calculation~\cite{Wang:2026qdx} thus fixes $\Gamma^{(3)}_{\parallel\log}$ and completes the N$^4$LL
evolution. Operators with more than two color charges first enter at N$^5$LL or are contained in $P^{(2)}$ and do not
modify this result~\cite{SupplementalMaterial}.

\begin{figure}[t]
  \centering
  \includegraphics[width=\columnwidth]{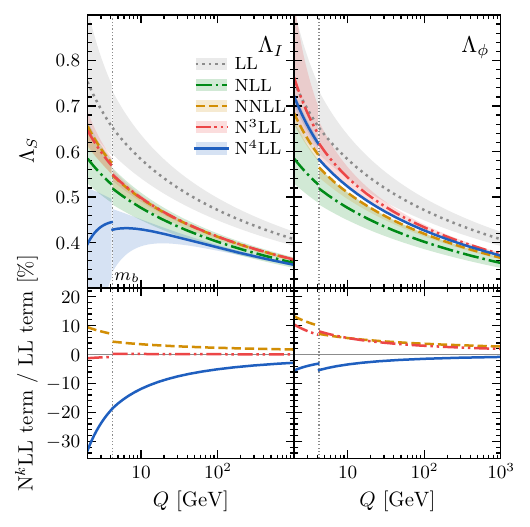}
  \caption{Growth rates $\Lambda_I$ and $\Lambda_\phi$ from LL to N$^4$LL (upper row) and the NNLL to N$^4$LL terms
  relative to the LL term (lower row). Bands show renormalization scale $\mu$ between $Q/2$ and $2Q$.
  Two-loop running from $\alpha_s(m_Z)=0.118$ with $n_f=4$ and $5$, matched at two
  loops~\cite{Bernreuther:1981sg,Larin:1994va} at $m_b=4.18\,$GeV.}
  \label{fig:grades}
\end{figure}

\emph{Growth rates for quark and gluon sources.}---The N$^4$LL growth rates for a quark current $\gamma^*\to q\bar q$
($S=I$) and a scalar gluon source $\phi\to gg$ ($S=\phi$) coupled to $G^a_{\mu\nu}G^{a\,\mu\nu}$~\cite{Inami:1982xt} are
shown in Fig.~\ref{fig:grades}. For the quark current, the N$^4$LL correction
dominates over the nearly vanishing N$^3$LL term and pushes $\Lambda_I$ outside the N$^3$LL scale-variation band,
whereas the scalar gluon source receives a much smaller N$^4$LL shift and remains better behaved perturbatively.

\begin{figure}[t]
  \centering
  \includegraphics[width=\columnwidth]{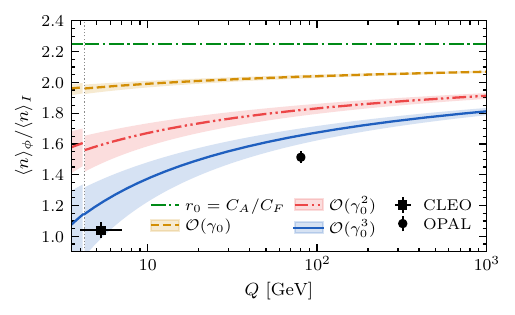}
  \caption{Ratio $\langle n\rangle_\phi/\langle n\rangle_I$ on the growing branch,
  truncated at $r_0$ and through $\gamma_0$, $\gamma_0^2$, and $\gamma_0^3$, which enter $\ln\langle n\rangle_\phi$
  at NLL to N$^4$LL. The points are measured ratios of charged multiplicities of gluon jets from a color-singlet
  point source and light-quark jets~\cite{CLEO:1997mqo,OPAL:1999jkz}, at $Q$ equal to the mass of the two-jet
  system for CLEO (the bar shows the range $4$ to $7\,$GeV) and to twice the jet energy for OPAL.}
  \label{fig:ratio}
\end{figure}

The origin of the large quark-current correction lies in the gluon-to-quark multiplicity
ratio~\cite{Mueller:1983cq,Gaffney:1984yd,Dremin:1999ji}. Because the two sources
share the same nonperturbative detector coefficients, their ratio depends on $Q$ only through $\alpha_s(Q)$ and
satisfies
\begin{equation}
  \begin{gathered}
    r=\frac{\langle n\rangle_\phi}{\langle n\rangle_I}=r_0\bigl(1-r_1\gamma_0-r_2\gamma_0^2-r_3\gamma_0^3\bigr),
    \\
    \Lambda_\phi-\Lambda_I=\frac{d\ln r}{d\ln Q},
  \end{gathered}
  \label{eq:ratio}
\end{equation}
with $r_0=C_A/C_F$ on the growing branch. Differentiating Eq.~\eqref{eq:ratio} gives the N$^4$LL difference between the
two growth rates,
\begin{equation}
  a_4^I-a_4^\phi=\frac{\beta_0}{8C_A}\bigl(3r_3+3r_1r_2+r_1^3\bigr)+\frac{\beta_1}{(8C_A)^2}\,r_1.
  \label{eq:a4-difference}
\end{equation}
Because $\Gamma_D$ and $\bm H_S$ are even in $t$ while $dt/d\ln Q$ is odd in $t$, continuing
$t\to-t$ maps the growing branch to the decaying branch with rate $\Lambda_S(-t)$. The rate therefore splits into an
even-parity part (odd $n$), shared by both branches and generating the modified leading-logarithmic prefactor
$a^b$~\cite{Mueller:1982cq,Dokshitzer:1991wu} and its integer-power corrections in $a$, and an odd-parity part (even
$n$), which flips sign between them and generates the exponential growth and its odd-power corrections in $\sqrt a$.
Since $d/d\ln Q$ preserves parity in $t$, $r_3$ feeds purely into the odd-parity N$^4$LL difference in
Eq.~\eqref{eq:a4-difference} and dominates $a_4^I-a_4^\phi$. For $N_c=3$ and $n_f=5$,
\begin{equation}
  a_4^I\simeq 1.0282,
  \qquad
  a_4^\phi\simeq 0.2963,
\end{equation}
with the $r_3$ term accounting for about $87\%$ of the difference. Thus $r_3$ must be treated consistently with $a_4^S$,
as noted in Ref.~\cite{Dremin:2000ep}, and both are obtained here at N$^4$LL. In QCD, the coefficients $r_k$ are positive and grow
with $k$, so including the $\gamma_0^3$ term in Fig.~\ref{fig:ratio} lowers $r$ further below $C_A/C_F$ and outside the
$\mathcal O(\gamma_0^2)$ scale band, moving toward the still lower measured gluon-to-quark multiplicity
ratios~\cite{CLEO:1997mqo,OPAL:1999jkz}.

The third eigenmode of $\Gamma_D$ defines the slow branch. At leading order it couples only to the quark detector $D_q$,
and because it has no partner under $t\to-t$, its growth rate $\Lambda_I^\perp$ and gluon-to-quark ratio $r^\perp$ are
even in $t$, starting at order $\alpha_s$~\cite{SupplementalMaterial}. Together with the growing and decaying solutions,
these three branches span the solution space of Eq.~\eqref{eq:growth}, so the nonperturbative coefficients $\bm C(Q_0)$
at a reference scale $Q_0$ enter only through the three branch normalizations $n_+$, $n_-$, and $n_\perp$,
\begin{equation}
  \langle n\rangle_I(Q)=n_+e^{\int\Lambda_I(t)}+n_-e^{\int\Lambda_I(-t)}+n_\perp e^{\int\Lambda_I^\perp},
  \label{eq:three-branch}
\end{equation}
where the integrals run over $\ln Q'$ from $Q_0$ to $Q$. Multiplying the three terms by $r(t)$, $r(-t)$, and
$r^\perp(t)$ yields $\langle n\rangle_\phi(Q)$. At N$^4$LL, both multiplicities require the growth
rates through $t^5$ and the ratios through $t^3$ on all three branches.

\begin{figure}[t]
  \centering
  \includegraphics[width=\columnwidth]{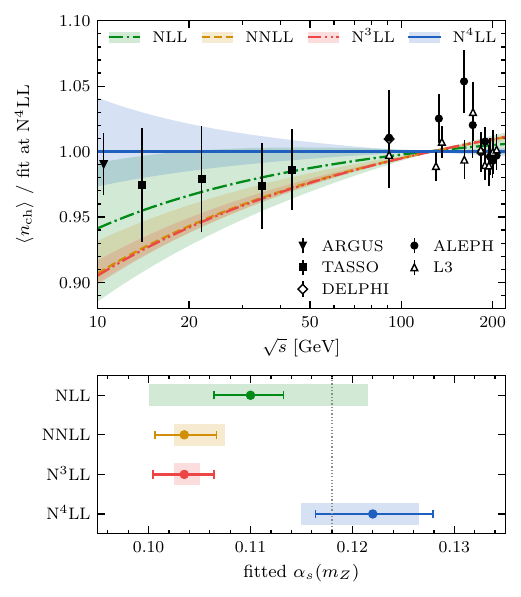}
  \caption{Upper panel: measured mean charged multiplicity in $e^+e^-$ annihilation~\cite{ARGUS:1991ztk,TASSO:1989orr,
  DELPHI:1990ohs,ALEPH:2003obs,L3:2004cdh} and fits from NLL to N$^4$LL at $\alpha_s(m_Z)=0.118$ (bands show
  $\mu\in[Q/2,2Q]$), normalized to the N$^4$LL fit at $\mu=Q$. Lower panel: $\alpha_s(m_Z)$ fitted at
  each order, showing the $\Delta\chi^2=1$ interval at $\mu=Q$, a box for the $\mu\in[Q/2,2Q]$ scale variation,
  and the world average $0.118$ (dotted line). The fits use the growing branch, $n_f=5$, and two-loop running, with
  statistical and systematic errors added in quadrature.}
  \label{fig:data}
\end{figure}

\emph{Comparison with $e^+e^-$ data.}---We compare the quark-current prediction with 25 measurements of the mean charged multiplicity $\langle n_{\rm ch}\rangle$
in $e^+e^-$ annihilation between $Q=\sqrt s=10.47$ and
$206\,$GeV~\cite{ARGUS:1991ztk,TASSO:1989orr,DELPHI:1990ohs,ALEPH:2003obs,L3:2004cdh}, absorbing the charged-to-total
hadron ratio into the branch normalizations of Eq.~\eqref{eq:three-branch}. Unlike fits based on approximate
higher-order multiplicity ratios, the present analysis employs complete physical growth rates for color-singlet sources
at N$^4$LL accuracy. Using the growing branch alone with $n_+$
as the only free parameter, as shown in the upper panel of Fig.~\ref{fig:data}, setting the coupling to the world average
$\alpha_s(m_Z)=0.118$~\cite{ParticleDataGroup:2026mpi} yields a marked improvement at N$^4$LL, reducing $\chi^2$ from
$36.6$ at N$^3$LL to $15.9$ at N$^4$LL for 24 degrees of freedom.

Leaving $\alpha_s(m_Z)$ free in the same growing-branch fit confirms this shift, as shown in the lower panel of
Fig.~\ref{fig:data}. While NNLL and N$^3$LL both prefer $\alpha_s(m_Z)=0.104\pm0.003$, the N$^4$LL fit gives
$\alpha_s(m_Z)=0.122\pm0.006^{+0.005}_{-0.007}$, where the second uncertainty reflects scale variation over
$\mu\in[Q/2,2Q]$, in agreement with $0.118$.

Allowing $n_\perp$ to vary at $\alpha_s(m_Z)=0.118$ enables every order to describe the data, but the N$^3$LL fit requires a
slow-branch contribution of about $4\%$ of $\langle n_{\rm ch}\rangle(m_Z)$, differing from zero by at least $2.8\sigma$,
whereas the N$^4$LL fit is consistent with $n_\perp=0$. Without the N$^4$LL reduction in the growth rate, lower-order
fits compensate through either a smaller coupling or a nonzero subleading branch.

Varying the data selection, including $b\bar b$ subtraction~\cite{SupplementalMaterial}, gives
$\alpha_s(m_Z)$ between $0.120$ and $0.132$ at N$^4$LL, compared with $0.102$ to $0.107$ at NNLL and N$^3$LL. Adding an
unknown even-parity N$^5$LL term $-a_5\gamma_0^6$ introduces a correlation with $\alpha_s(m_Z)$, and the data constrain
$a_5<0.56$ in the joint $68\%$ region~\cite{SupplementalMaterial}.

\emph{Conclusions.}---Formulating hadron multiplicity evolution as DGLAP--BFKL light-ray operator mixing at $N=1$
yields a systematic order counting in $\sqrt{\alpha_s}$: at N$^{2m}$LL, only the single $(m+1)$-loop element
$\Gamma^{(m+1)}_{\parallel\log}$ is needed beyond lower-loop orders, and fixed-$N$ $\overline{\rm MS}$ matching
extracts it to all orders from the $x^{-1}$ terms of $P^{(m)}$. At $m=2$, we obtain the complete N$^4$LL growth rates
for a quark current and a scalar gluon source in SU$(N_c)$ on all three evolution branches. For the quark current, the
slow approach of the gluon-to-quark multiplicity ratio to $C_A/C_F$ suppresses the N$^4$LL growth rate enough to match
$e^+e^-$ multiplicity data at the world-average coupling.

The three-loop generator, including multi-Reggeon mixing, and two-loop source coefficients will determine N$^5$LL, after
which the $x^{-1}$ terms of $P^{(3)}$ will complete N$^6$LL~\cite{SupplementalMaterial}. A direct phenomenological application is
the gluon-to-quark multiplicity ratio inside jets with realistic jet definitions. Beyond leading twist, extending this
mixing framework to higher-twist small-$x$ resummation~\cite{Korchemsky:2003rc,Braun:2009vc} may link collinear
light-ray operators directly to multi-Reggeon trajectories and their high-energy singularities.

\begin{acknowledgments}
The author thanks Hua Xing Zhu for helpful discussions.

\emph{AI Use Disclosure.} The author used Claude (Opus 5.5, Anthropic) to assist with manuscript preparation and
cross-checking of analytical derivations. All AI-assisted outputs were reviewed and independently verified by the
author, who takes full responsibility for the scientific content of this work.
\end{acknowledgments}

\bibliographystyle{apsrev4-2}
\bibliography{references}

\clearpage
\onecolumngrid
\allowdisplaybreaks
\setcounter{equation}{0}
\setcounter{table}{0}
\setcounter{figure}{0}
\renewcommand{\theequation}{S\arabic{equation}}
\renewcommand{\thetable}{S\arabic{table}}
\renewcommand{\thefigure}{S\arabic{figure}}

\begin{center}
  \textbf{\large Supplemental Material}
\end{center}

\section{Conventions}

We use $a=\alpha_s(Q)/(4\pi)$, $t=\sqrt a$, $\gamma_0=\sqrt{8C_Aa}$, $T_F=\frac12$, $r_C=C_F/C_A$, and $r_f=n_f/C_A$.
The coupling runs with $da/d\ln\mu=-2\sum_k\beta_ka^{k+2}$,
$\beta_0=\frac{11}{3}C_A-\frac23n_f$, and $\beta_1=\frac{34}{3}C_A^2-2C_Fn_f-\frac{10}{3}C_An_f$, so that
$\dot t\equiv dt/d\ln Q=-\beta_0t^3-\beta_1t^5$ through the order needed. The multiplicities are normalized to the total rates
of the sources. The coefficients below are those of Eqs.~\eqref{eq:rate} and \eqref{eq:ratio} on the growing branch,
and of Eq.~\eqref{eq:slow} on the slow branch.

\section{Schur complement and eigenvalue of \texorpdfstring{$D_\perp$}{D-perp}}

Eliminating $D_\perp$ from $\Gamma_D-(\delta+\gamma)\bm1$ via the Schur complement yields the pair of eigenvalues
$\delta+\gamma$ associated with the $(D_\parallel,D_{\log})$ block as solutions of
\begin{equation}
  \begin{split}
    \gamma={}&\tfrac12\bigl(\widetilde\Gamma_{\parallel\parallel}+\widetilde\Gamma_{\log\log}-\delta\bigr)
    \\
    &\pm\tfrac12\sqrt{\bigl(\widetilde\Gamma_{\parallel\parallel}-\widetilde\Gamma_{\log\log}+\delta\bigr)^2
    +4\,\widetilde\Gamma_{\parallel\log}\bigl(\pi+\widetilde\Gamma_{\log\parallel}\bigr)},
  \end{split}
  \label{eq:self-consistent}
\end{equation}
where $\widetilde\Gamma_{ij}=\Gamma_{ij}+\Gamma_{i\perp}\Gamma_{\perp j}/(\gamma-\Gamma_{\perp\perp})$ for
$i,j\in\{\parallel,\log\}$. At leading order, keeping only the tree-level component $\pi$ and the one-loop component
$\Gamma^{(1)}_{\parallel\log}=8C_A/\pi$ gives Eq.~\eqref{eq:leading-sqrt}, while the $D_\perp$-mixing term in
$\widetilde\Gamma$ is $\mathcal O(a^2/\gamma)=\mathcal O(a^{3/2})$ at $\delta=0$ and therefore subleading.

For an eigenvalue $\delta+\gamma_\perp$ of $\Gamma_D$ with $\gamma_\perp=\mathcal O(a)$, we eliminate the block
$(D_\parallel,D_{\log})$ instead of $D_\perp$. The corresponding block of $\Gamma_D-(\delta+\gamma_\perp)\bm1$ is
\begin{equation}
  \mathsf B=
  \begin{pmatrix}
    \Gamma_{\parallel\parallel}-\gamma_\perp & \Gamma_{\parallel\log}\\
    \pi+\Gamma_{\log\parallel} & \Gamma_{\log\log}-\delta-\gamma_\perp
  \end{pmatrix},
  \qquad
  \det\mathsf B=-\pi a\,\Gamma^{(1)}_{\parallel\log}+\mathcal O(a^2,a\delta)=-8C_Aa+\mathcal O(a^2,a\delta),
  \label{eq:slow-block}
\end{equation}
and for $\det\mathsf B\neq0$ the eigenvalue condition becomes
\begin{equation}
  \gamma_\perp=\Gamma_{\perp\perp}-\bigl(\Gamma_{\perp\parallel},\Gamma_{\perp\log}\bigr)\,\mathsf B^{-1}
  \begin{pmatrix}\Gamma_{\parallel\perp}\\\Gamma_{\log\perp}\end{pmatrix}.
  \label{eq:slow-eigenvalue}
\end{equation}
Dividing Eq.~\eqref{eq:slow-eigenvalue} by $a$ expresses $\gamma_\perp/a$ as an analytic function of $a$, $\delta$, and
$\gamma_\perp/a$ near the origin whose dependence on $\gamma_\perp/a$ starts at $\mathcal O(a)$, since
$\det\mathsf B/a=-8C_A+\mathcal O(a,\delta)$. By the implicit-function theorem, $\gamma_\perp/a$ is analytic at
$a=\delta=0$, so the eigenvalue has no poles at $N=1$ to any order. At $\delta=0$ its leading term is
$\gamma_\perp=a\bigl(\Gamma^{(1)}_{\perp\perp}-\Gamma^{(1)}_{\perp\log}\Gamma^{(1)}_{\parallel\perp}/\Gamma^{(1)}_{\parallel\log}\bigr)$.

\section{Order counting}

Under a finite renormalization $\bm C'=\bm S\bm C$ and $\bm H'_S=\bm H_S\bm S^{-1}$ with
$\bm S(a)=\bm1+\mathcal O(a)$, Eq.~\eqref{eq:growth} transforms the generator as
\begin{equation}
  (\Gamma'_D)^{\mathsf T}=\bm S\Gamma_D^{\mathsf T}\bm S^{-1}-\frac{d\bm S}{d\ln Q}\bm S^{-1},
  \label{eq:coord-transform}
\end{equation}
whose second term is $\mathcal O(\beta_0a^2)$.

To organize the evolution as a series in $t=\sqrt a$, we rescale the detector coefficients by
\begin{equation}
  \bm c=\mathsf W\bm C,
  \qquad
  \mathsf W=\mathrm{diag}\bigl(t^{w_\perp},t^{w_\parallel},t^{w_{\log}}\bigr),
  \qquad
  w_{\log}=0.
\end{equation}
At $\delta=0$, Eq.~\eqref{eq:growth} then becomes
\begin{equation}
  \frac{d\bm c}{d\ln Q}=\bigl(-\mathsf W\,\Gamma_D^{\mathsf T}\,\mathsf W^{-1}+\dot{\mathsf W}\,\mathsf W^{-1}\bigr)\bm c,
  \qquad
  \bigl[\mathsf W\,\Gamma_D^{\mathsf T}\,\mathsf W^{-1}\bigr]_{ji}
  =\sum_{l\geq0}t^{2l+w_j-w_i}\,\Gamma^{(l)}_{ij}.
  \label{eq:rescaled-raw}
\end{equation}
Balancing the tree-level component $\Gamma^{(0)}_{\log\parallel}=\pi$ of order $t^{w_\parallel-w_{\log}}$ against the
one-loop component $\Gamma^{(1)}_{\parallel\log}$ of order $t^{2+w_{\log}-w_\parallel}$, and assigning equal weight to the
two DGLAP detectors, determines
\begin{equation}
  w_\parallel-w_{\log}=2+w_{\log}-w_\parallel,
  \qquad
  w_\perp=w_\parallel
  \;\implies\;
  (w_\perp,w_\parallel,w_{\log})=(1,1,0).
  \label{eq:weights}
\end{equation}
Factoring out the leading scale $t$ yields the series
\begin{equation}
  \frac{d\bm c}{d\ln Q}=-t\,\mathsf M(t)\,\bm c,
  \qquad
  \mathsf M_{ji}(t)=\sum_{l\geq0}t^{2l-1+w_j-w_i}\,\Gamma^{(l)}_{ij}+\delta_{ij}\,w_i\sum_{k\geq0}\beta_k\,t^{2k+1}.
  \label{eq:rescaled}
\end{equation}

Writing the solution along an evolution branch as
\begin{equation}
  \bm c=\exp\biggl(\int t\lambda\,d\ln Q\biggr)\,\bm u
  \;\implies\;
  \lambda\bm u+\frac{\dot t}{t}\,\partial_t\bm u=-\mathsf M\bm u,
\end{equation}
the leading matrix at order $t^0$ is
\begin{equation}
  \mathsf M_0=
  \begin{pmatrix}
    0 & 0 & 0 \\
    0 & 0 & \pi \\
    \Gamma^{(1)}_{\perp\log} & \Gamma^{(1)}_{\parallel\log} & 0
  \end{pmatrix},
  \qquad
  \lambda_0=\sqrt{\pi\Gamma^{(1)}_{\parallel\log}}.
  \label{eq:M0}
\end{equation}
Thus $-\mathsf M_0$ has three distinct eigenvalues $+\lambda_0$, $-\lambda_0$, and $0$, corresponding to the growing,
decaying, and slow branches of Eq.~\eqref{eq:three-branch}. Their right eigenvectors $\bm u_0^\pm,\bm u_0^\perp$ and
left eigenvectors $\bm\ell_0^\pm$ are
\begin{equation}
  \begin{aligned}
    \bm u_0^\pm&=\Bigl(0,\,1,\,\mp\frac{\lambda_0}{\pi}\Bigr),
    &
    \bm\ell_0^\pm&=\Bigl(\frac{\pi\,\Gamma^{(1)}_{\perp\log}}{\lambda_0^2},\,1,\,\mp\frac{\pi}{\lambda_0}\Bigr),
    \\
    \bm u_0^\perp&=\Bigl(1,\,-\frac{\Gamma^{(1)}_{\perp\log}}{\Gamma^{(1)}_{\parallel\log}},\,0\Bigr),
    &
    \bm\ell_0^\pm\cdot\bm u_0^\pm&=2.
  \end{aligned}
  \label{eq:eigenvectors}
\end{equation}

On the growing branch, where $\bm u_0=\bm u_0^+$, $\bm\ell_0=\bm\ell_0^+$, and $u_\parallel=1$, first-order perturbation
theory for the simple eigenvalue $+\lambda_0$ gives
\begin{equation}
  \delta(t\lambda)=-\frac{t}{2}\,\bm\ell_0\cdot(\delta\mathsf M)\,\bm u_0.
\end{equation}
For $i,j\in\{\parallel,\log\}$, the product $\ell_{0,j}u_{0,i}$ is nonzero and
\begin{equation}
  \delta(t\lambda)\big|_{\Gamma^{(l)}_{ij}}
  =-\frac12\,\ell_{0,j}u_{0,i}\,\Gamma^{(l)}_{ij}\,t^{\,2l+w_j-w_i}
  =\mathcal O(t^{n+1})
  \;\implies\;
  n=2l-1+w_j-w_i,
  \label{eq:order-generator}
\end{equation}
establishing Eq.~\eqref{eq:log-order}. Because $u_{0,\perp}=0$ while $\ell_{0,\perp}\propto\Gamma^{(1)}_{\perp\log}$
enters at $n=0$, matrix elements carrying an index $\perp$ appear only in pairs via intermediate transitions through
$D_\perp$, where $w_\perp$ cancels:
\begin{equation}
  \Gamma^{(l_1)}_{i\perp}\,\Gamma^{(l_2)}_{\perp j}
  \sim t^{(2l_1-1+w_\perp-w_i)+(2l_2-1+w_j-w_\perp)}
  =t^{n_1+n_2}
  \;\implies\;
  n=n_1+n_2=2(l_1+l_2)-2+w_j-w_i.
  \label{eq:order-perp}
\end{equation}
Both lowest-order off-diagonal elements are nonzero~\cite{Wang:2026qdx},
\begin{equation}
  \Gamma^{(1)}_{\perp\log}=-\frac{8C_F}{\pi}\quad(n=0),
  \qquad
  \Gamma^{(1)}_{\parallel\perp}=-\frac{4C_F\bigl[C_A^2+n_f(C_A-2C_F)\bigr]}{3(C_A^2+C_F^2)}\quad(n=1).
\end{equation}
A component $\Gamma^{(l)}_{i\perp}$ with $i\neq\perp$ therefore enters at the order given by Eq.~\eqref{eq:log-order}. By
contrast, the $\perp$ row $\Gamma^{(l)}_{\perp j}$ enters one order later, at $n=2l-1+w_j$, because the growing solution
acquires its $D_\perp$ component only at order $t$,
\begin{equation}
  u_\perp=-t\,\frac{\Gamma^{(1)}_{\parallel\perp}}{\lambda_0}+\mathcal O(t^2).
\end{equation}
On the slow branch, whose leading component is $D_\perp$, no such suppression occurs.

Combining the branch solution with the source coefficients gives
\begin{equation}
  \bm H_S\cdot\bm C=\exp\biggl(\int t\lambda\,d\ln Q\biggr)\frac{F}{t},
  \qquad
  F=\sum_i t^{1-w_i}H_{S,i}\,u_i,
\end{equation}
from which the growth rate follows as
\begin{equation}
  \Lambda_S=t\lambda-\frac{\dot t}{t}+\dot t\,\partial_t\ln F,
  \qquad
  \dot t=-\sum_{k\geq0}\beta_k\,t^{2k+3}.
  \label{eq:rate-source}
\end{equation}
Across a heavy-quark threshold $\mu=m_h$, $\overline{\rm MS}$ decoupling relates the couplings
by~\cite{Bernreuther:1981sg,Larin:1994va,Chetyrkin:1997sg}
\begin{equation}
  a^{(n_f-1)}=a^{(n_f)}\biggl[1+\sum_{l\geq2}c_l\,\bigl(a^{(n_f)}\bigr)^l\biggr].
\end{equation}
The leading shifts of $\Lambda_S$ from the running coupling $\beta_k$, the source coefficients $\bm H_S^{(l)}$ with
$l\geq1$, and the decoupling coefficients $c_l$ are therefore
\begin{equation}
  \begin{aligned}
    \delta\Lambda_S\big|_{\beta_k}
    &=\bigl(1-\tfrac12\ell_{0,\parallel}w_\parallel u_{0,\parallel}\bigr)\beta_k\,t^{2k+2}
    =\tfrac12\beta_k\,t^{2k+2}
    &&\implies\; n=2k+1\;\;(\text{even}),
    \\
    \delta\Lambda_S\big|_{H^{(l)}_{S,i}}
    &\sim t^3\,\partial_t\bigl(t^{2l+1-w_i}\bigr)\sim t^{2l+3-w_i}
    &&\implies\; n=2l+2-w_i\;\;(i=\parallel\text{ even},\;i=\log\text{ odd}),
    \\
    \delta\Lambda_S\big|_{c_l}
    &=\tfrac12\lambda_0 c_l\,t^{2l+1}\;\;(l\geq2)
    &&\implies\; n=2l\;\;(\text{odd}).
  \end{aligned}
  \label{eq:order-other}
\end{equation}

\section{Fixed-\texorpdfstring{$N$}{N} matching}

To derive Eq.~\eqref{eq:pole}, we relate the intersection-scheme generator $\Gamma_D$ to the fixed-$N$
$\overline{\rm MS}$ anomalous dimension at $N=1-\delta$. In $d=4-2\epsilon$ dimensions, the intersection scheme expands
around $\delta=0$ at fixed $\epsilon$ before subtracting poles, so that $\Gamma_D$ is regular at $\delta=0$. By
contrast, fixed-$N$ $\overline{\rm MS}$ subtracts pure $1/\epsilon$ poles at fixed $\delta\neq0$ and expands around
$\delta=0$ afterward. Because the two limits do not commute on analytic spin poles at $\delta\sim\epsilon$, matching
between the two schemes requires both a basis change $\mathsf T_0$ and a finite renormalization $\bm\Xi$.

Transforming between the intersection basis $(\mu_D^\delta D_\perp,\mu_D^\delta D_\parallel,D_{\log})$ and the flavor
basis $(\mu_D^\delta D_q,\mu_D^\delta D_g,D_B)$ gives
\begin{equation}
  \begin{pmatrix} \mu_D^\delta D_\perp \\ \mu_D^\delta D_\parallel \\ D_{\log} \end{pmatrix}
  =\mathsf T_0\begin{pmatrix} \mu_D^\delta D_q \\ \mu_D^\delta D_g \\ D_B \end{pmatrix},
  \qquad
  \mathsf T_0=\begin{pmatrix} P_\cap & 0 \\ \frac{\pi}{\delta}(C_F,C_A) & \frac{1}{\delta} \end{pmatrix},
  \qquad
  \mathsf T_0^{-1}=\begin{pmatrix} P_\cap^{-1} & 0 \\ -\pi(0,1) & \delta \end{pmatrix},
  \label{eq:T0}
\end{equation}
where
\begin{equation}
  P_\cap=\begin{pmatrix} C_A & -C_F \\ C_F & C_A \end{pmatrix},
  \qquad
  (C_F,C_A)P_\cap^{-1}=(0,1).
\end{equation}
In the flavor basis, the transformed generator expands as
\begin{equation}
  \widehat\Gamma_D=\mathsf T_0^{-1}\Gamma_D\mathsf T_0
  =\widehat{\mathcal J}+\sum_{l\geq1}a^l\widehat\Gamma^{(l)},
  \qquad
  \widehat{\mathcal J}=\mathrm{diag}(\delta,\delta,0),
  \qquad
  \widehat\Gamma^{(l)}=\mathsf T_0^{-1}\Gamma^{(l)}\mathsf T_0.
\end{equation}
Its $(q,g)$ block and $B$ row take the form
\begin{equation}
  \begin{aligned}
    \widehat\Gamma^{(l)}\big|_{qg}&=P_\cap^{-1}\Gamma^{(l)}\big|_{\perp\parallel}P_\cap+\frac{\pi}{\delta}\begin{pmatrix}\Gamma^{(l)}_{q\log}\\\Gamma^{(l)}_{g\log}\end{pmatrix}(C_F,C_A),
    \\
    \widehat\Gamma^{(l)}\big|_{B,qg}&=\delta\,\Gamma^{(l)}_{\log\cdot}P_\cap+\pi\,\Gamma^{(l)}_{\log\log}(C_F,C_A)-\pi(0,1)P_\cap\,\widehat\Gamma^{(l)}\big|_{qg},
  \end{aligned}
  \label{eq:gamma-blocks}
\end{equation}
where $\Gamma^{(l)}|_{\perp\parallel}$ denotes the $(D_\perp,D_\parallel)$ block of $\Gamma^{(l)}$, and
\begin{equation}
  \begin{pmatrix}\Gamma^{(l)}_{q\log}\\\Gamma^{(l)}_{g\log}\end{pmatrix}=P_\cap^{-1}\begin{pmatrix}\Gamma^{(l)}_{\perp\log}\\\Gamma^{(l)}_{\parallel\log}\end{pmatrix}.
\end{equation}
Since $\Gamma^{(l)}$ is regular at $\delta=0$, the $1/\delta$ pole of $\widehat\Gamma^{(l)}|_{qg}$ comes solely from the rank-one
term proportional to the $D_{\log}$ column, while the $D_{\log}$ row $\Gamma^{(l)}_{\log\cdot}$ enters
$\widehat\Gamma^{(l)}|_{B,qg}$ at $\mathcal O(\delta)$.

In the flavor basis, the intersection-scheme counterterm $\widehat Z$ subtracts the analytic spin poles at
$\delta\sim\epsilon$~\cite{Wang:2026qdx}. At fixed $\delta\neq0$ these poles are regular in $\epsilon$, so
$\widehat Z$ factorizes uniquely into pure $1/\epsilon$ poles and a finite renormalization matrix $\bm\Xi$:
\begin{equation}
  \widehat Z=Z_{\overline{\rm MS}}\,\bm\Xi,
  \qquad
  \bm\Xi=\bm1+\sum_{l\geq1}a^l\bm\Xi_l,
  \qquad
  \Gamma_{\overline{\rm MS}}=\bm\Xi\,\widehat\Gamma_D\,\bm\Xi^{-1}+(\mu_D\partial_{\mu_D}\bm\Xi)\,\bm\Xi^{-1},
  \label{eq:finite-renorm}
\end{equation}
evaluated at $\mu=\mu_D$. In $Z_{\overline{\rm MS}}$, the $(q,g)$ block decouples from $D_B$ and reproduces the
fixed-$N$ timelike anomalous dimension, $\Gamma_{\overline{\rm MS}}|_{qg}=-2P(N)$. Because $\widehat{\mathcal J}$ is
proportional to the identity on the $(q,g)$ block, $[\bm\Xi_l,\widehat{\mathcal J}]$ vanishes there at every loop order
$l$. Expanding Eq.~\eqref{eq:finite-renorm} to order $a^3$ yields
\begin{equation}
  \begin{split}
    \Gamma^{(3)}_{\overline{\rm MS}}\big|_{qg}={}&\widehat\Gamma^{(3)}\big|_{qg}+[\bm\Xi_1,\widehat\Gamma^{(2)}]\big|_{qg}
    +\Bigl([\bm\Xi_2,\widehat\Gamma^{(1)}]-[\bm\Xi_1,\widehat\Gamma^{(1)}]\bm\Xi_1
    -[\bm\Xi_2,\widehat{\mathcal J}]\bm\Xi_1
    \\
    &+[\bm\Xi_1,\widehat{\mathcal J}](\bm\Xi_1^2-\bm\Xi_2)
    -2\beta_1\bm\Xi_1-4\beta_0\bm\Xi_2+2\beta_0\bm\Xi_1^2\Bigr)\Big|_{qg},
  \end{split}
  \label{eq:msbar-a3}
\end{equation}
where every term beyond $\widehat\Gamma^{(3)}|_{qg}$ and $[\bm\Xi_1,\widehat\Gamma^{(2)}]|_{qg}$ is determined at one and two loops.

In the commutator $[\bm\Xi_1,\widehat\Gamma^{(2)}]|_{qg}$, the two-loop $D_{\log}$ row enters only through the product
$(\bm\Xi_1)_{qg,B}\,\widehat\Gamma^{(2)}|_{B,qg}$. From the one-loop analytic spin pole in the $(g,B)$
counterterm~\cite{Wang:2026qdx}, the $(q,g)\times B$ column of $\bm\Xi_1$ is
\begin{equation}
  (\bm\Xi_1)_{qg,B}=\begin{pmatrix}0\\[2pt]\dfrac{8}{\pi\delta^2}\end{pmatrix}+\mathcal O(\delta^{-1}),
\end{equation}
which combines with the $\mathcal O(\delta)$ term in $\widehat\Gamma^{(2)}|_{B,qg}$ to produce a simple pole,
\begin{equation}
  \Bigl[(\bm\Xi_1)_{qg,B}\bigl(\delta\,\Gamma^{(2)}_{\log\cdot}P_\cap\bigr)\Bigr]_{\delta^{-1}}
  =\frac{8}{\pi}\begin{pmatrix}0\\1\end{pmatrix}
  \Bigl[\Gamma^{(2)}_{\log\perp}(C_A,-C_F)+\Gamma^{(2)}_{\log\parallel}(C_F,C_A)\Bigr].
  \label{eq:log-row-pole}
\end{equation}
Adding the $1/\delta$ pole of $\widehat\Gamma^{(3)}|_{qg}$ from Eq.~\eqref{eq:gamma-blocks} and absorbing all remaining one- and
two-loop terms into $R$ yields Eq.~\eqref{eq:pole}.

\section{All-order structure of the matching}

This section extends Eq.~\eqref{eq:pole} to order $a^{m+1}$, as used in Table~\ref{tab:ladder}. We determine the
lower-loop dependence of the finite renormalization, show that the $(m+1)$-loop generator enters the simple pole only
through its $D_{\log}$ column, and verify that the scheme dependence of the extracted matrix element cancels in
$\Lambda_S$.

\subsection{Lower-loop dependence of the finite renormalization}

The bare detectors depend on $\mu_D$ only through the tree-level factors $\mu_D^\delta$. In the flavor basis, the
intersection-scheme counterterm therefore obeys
\begin{equation}
  \widehat Z\,\widehat\Gamma_D=\widehat{\mathcal J}\,\widehat Z-\mu_D\partial_{\mu_D}\widehat Z,
  \qquad
  \mu_D\partial_{\mu_D}a=-2\epsilon a-2\sum_{k\geq0}\beta_ka^{k+2}.
  \label{eq:Z-evolution}
\end{equation}
With $\widehat Z=\sum_{l\geq0}a^l\widehat Z_l$, $\widehat Z_0=\bm1$, and $\widehat{\mathcal J}_i$ the diagonal elements of
$\widehat{\mathcal J}$, the order-$a^l$ term is
\begin{equation}
  \bigl(2l\epsilon+\widehat{\mathcal J}_i-\widehat{\mathcal J}_j\bigr)\bigl(\widehat Z_l\bigr)_{ij}
  =\biggl[\sum_{p=1}^{l}\widehat Z_{l-p}\,\widehat\Gamma^{(p)}-2\sum_{k=0}^{l-2}(l-k-1)\,\beta_k\,\widehat Z_{l-k-1}\biggr]_{ij},
  \label{eq:Z-recursion}
\end{equation}
which determines $\widehat Z_l$ from $\widehat\Gamma^{(p)}$ with $p\leq l$, including their $\mathcal O(\epsilon)$ terms, and from
$\beta_k$ with $k\leq l-2$. The factor on the left-hand side equals $2l\epsilon$ in the $(q,g)$ block and in the $BB$
element, and $2l\epsilon\pm\delta$ between $(q,g)$ and $B$, which generates the analytic spin poles at $\delta\sim\epsilon$.

At fixed $\delta\neq0$, the factorization in Eq.~\eqref{eq:finite-renorm} gives
\begin{equation}
  Z_l+\bm\Xi_l=\widehat Z_l-\sum_{p=1}^{l-1}Z_p\,\bm\Xi_{l-p},
  \label{eq:Xi-recursion}
\end{equation}
where $Z_l$ is the order-$a^l$ coefficient of $Z_{\overline{\rm MS}}$ and contains the negative powers of $\epsilon$ on the
right-hand side, while $\bm\Xi_l$ contains the remaining terms. Because $Z_p$ has poles up to $\epsilon^{-p}$, the value of
$\bm\Xi_l$ at $\epsilon=0$ requires $\widehat Z_{l'}$ through $\mathcal O(\epsilon^{l-l'})$ for all $l'\leq l$.

The $(q,g)$ block of $Z_{\overline{\rm MS}}$ decouples from $D_B$ at every loop order. If the elements of
$Z_{\overline{\rm MS}}$ and $\Gamma_{\overline{\rm MS}}$ between $(q,g)$ and $B$ vanish below $l$ loops,
Eq.~\eqref{eq:Z-evolution} applied to $Z_{\overline{\rm MS}}$ gives
$\Gamma^{(l)}_{\overline{\rm MS}}|_{iB}=(2l\epsilon+\delta)\,Z_l|_{iB}$ for $i=q,g$, and the same relation with
$\delta\to-\delta$ for the $B$ row. The left-hand side is finite as $\epsilon\to0$, whereas $\delta$ times the highest pole
of $Z_l|_{iB}$ is not canceled by any other term, so both sides vanish.

Let $\overline{\bm\Xi}_l$ denote the coefficients of $\bm\Xi^{-1}$, with $\bm\Xi_0=\overline{\bm\Xi}_0=\bm1$. At order
$a^{m+1}$, Eq.~\eqref{eq:finite-renorm} becomes
\begin{equation}
  \begin{split}
    \Gamma^{(m+1)}_{\overline{\rm MS}}\big|_{qg}
    =\biggl\{\widehat\Gamma^{(m+1)}
    &+\sum_{i=1}^{m}[\bm\Xi_i,\widehat{\mathcal J}]\,\overline{\bm\Xi}_{m+1-i}
    +\sum_{p=1}^{m}\sum_{i=0}^{m+1-p}\bm\Xi_i\,\widehat\Gamma^{(p)}\,\overline{\bm\Xi}_{m+1-p-i}
    \\
    &-2\sum_{k=0}^{m-1}\beta_k\sum_{i=1}^{m-k}i\,\bm\Xi_i\,\overline{\bm\Xi}_{m-k-i}\biggr\}\bigg|_{qg},
  \end{split}
  \label{eq:msbar-all-orders}
\end{equation}
where $\sum_{i=0}^{m+1}\bm\Xi_i\overline{\bm\Xi}_{m+1-i}=0$ combines the terms with $\widehat{\mathcal J}$ into
commutators. The commutator $[\bm\Xi_{m+1},\widehat{\mathcal J}]$ vanishes in the $(q,g)$ block, where
$\widehat{\mathcal J}$ is proportional to the identity, and is omitted. Apart from $\widehat\Gamma^{(m+1)}$, the right-hand side
contains only $\widehat\Gamma^{(l)}$ and $\bm\Xi_l$ with $1\leq l\leq m$ and $\beta_k$ with $k\leq m-1$. For $m=2$,
Eq.~\eqref{eq:msbar-all-orders} reduces to Eq.~\eqref{eq:msbar-a3}.

\subsection{The \texorpdfstring{$(m+1)$}{(m+1)}-loop matrix element in the simple pole}

The weights in Eq.~\eqref{eq:log-order} also determine the order at which each term enters the poles at $N=1$. We count
$\delta$ and $\epsilon$ as $\mathcal O(t)$ together with $a=t^2$, expand the intersection-scheme generator around
$\delta=\epsilon=0$, and denote its coefficients of total degree $k\geq0$ by $\Gamma^{(l)}_{ij,k}$. The $D_{\log}$ row of
$\mathsf T_0$ is $\mathcal O(\delta^{-1})$ and the $D_{\log}$ column of $\mathsf T_0^{-1}$ is $\mathcal O(\delta)$. The
weights $(1,1,0)$ of the intersection basis therefore become equal for $D_q$, $D_g$, and $D_B$, and
$\Gamma^{(l)}_{ij,k}$ contributes to the elements of $a^l\widehat\Gamma^{(l)}$ at order $t^{n+1}$ with
\begin{equation}
  n=2l-1+w_j-w_i+k,
  \label{eq:order-delta}
\end{equation}
which reduces to Eq.~\eqref{eq:log-order} for $k=0$, while $\beta_k$ contributes at $n=2k+1$ as in
Eq.~\eqref{eq:order-other}. In Eq.~\eqref{eq:Z-recursion}, the generator and running terms are at least of order $t$, and
the factor on the left-hand side is homogeneous of degree one in $(\delta,\epsilon)$. By induction in $l$,
$a^l\widehat Z_l$ and hence $a^l\bm\Xi_l$ are at least of order $t^0$, so that
$\bm\Xi_l=\sum_{k\geq-2l}\delta^k\bm\Xi_{l,k}$.

The simple pole $a^{m+1}\delta^{-1}$ is of order $t^{2m+1}$, the order of the N$^{2m}$LL term of the growth rate. It
receives contributions only from
\begin{equation}
  \Gamma^{(l)}_{ij,k}\;\;\text{with}\;\;k\leq2(m-l)+1+w_i-w_j,
  \qquad
  \bm\Xi_{l,k}\;\;\text{with}\;\;{-2l}\leq k\leq2(m-l),
  \qquad
  \beta_k\;\;\text{with}\;\;k\leq m-1.
  \label{eq:input-depth}
\end{equation}
At $l=m$, the $(D_\perp,D_\parallel)$ block and the element $\Gamma^{(m)}_{\log\log}$ are required through
$\mathcal O(\delta)$, the $D_{\log}$ column through $\mathcal O(\delta^2)$, and the $D_{\log}$ row only at $\delta=0$.

At $l=m+1$, the first condition becomes $k\leq w_i-w_j-1$ and is satisfied only for $i\in\{\perp,\parallel\}$, $j=\log$, and
$k=0$. All other elements of the $(m+1)$-loop generator, as well as the $\delta$ dependence of its $D_{\log}$ column, enter
$\Gamma^{(m+1)}_{\overline{\rm MS}}|_{qg}$ from $\mathcal O(\delta^0)$ and affect only terms of $P^{(m)}$ that are less
singular than $x^{-1}$. Together with Eq.~\eqref{eq:gamma-blocks}, this gives
\begin{equation}
  \Bigl[\Gamma^{(m+1)}_{\overline{\rm MS}}\big|_{qg}\Bigr]_{\delta^{-1}}
  =R_{m+1}+\pi\begin{pmatrix}\Gamma^{(m+1)}_{q\log}\\\Gamma^{(m+1)}_{g\log}\end{pmatrix}(C_F,C_A),
  \label{eq:all-order-pole}
\end{equation}
where $R_{m+1}$ depends only on the terms of Eq.~\eqref{eq:input-depth} with $l\leq m$ and the left-hand side is twice the
$x^{-1}$ coefficient of $P^{(m)}$. For $m=2$, $R_3$ is the sum of $R$ and the terms with $\Gamma^{(2)}_{\log\perp}$ and
$\Gamma^{(2)}_{\log\parallel}$ in Eq.~\eqref{eq:pole}. Multiplying Eq.~\eqref{eq:all-order-pole} from the right by
$(C_F,C_A)^T$ determines the $D_{\log}$ column and hence $\Gamma^{(m+1)}_{\parallel\log}$ in
Eq.~\eqref{eq:all-order-matching}. Multiplying it by $(C_A,-C_F)^T$ removes the $(m+1)$-loop term and yields two
constraints on the lower-loop terms.

On the growing branch, the $\perp$ row enters one order later than in Eq.~\eqref{eq:log-order}. The element
$\Gamma^{(m+1)}_{\perp\log}$ and the components $H^{(m)}_{Sq}$ and $H^{(m)}_{Sg}$ therefore first contribute at
N$^{2m+1}$LL, and $\Gamma^{(m+1)}_{\parallel\log}$ is the only $(m+1)$-loop matrix element at N$^{2m}$LL.
For $m=1$, the $1/\delta$ pole of the NLO timelike splitting functions~\cite{Curci:1980uw,Furmanski:1980cm} agrees with the
two-loop $D_{\log}$ column~\cite{Wang:2026qdx}, reproducing the all-order prediction of the leading and next-to-leading
$N=1$ poles from the one-loop dilatation matrix in Eqs.~(4.54) and (4.57) of Ref.~\cite{Chang:2025zib}.

\subsection{Cancellation of the scheme dependence}

The extracted $D_{\log}$ column depends on the choice of the intersection scheme. Two choices are related by the finite
renormalization $\bm C'=\bm S\bm C$ of Eq.~\eqref{eq:coord-transform}, where $\bm S=\bm1+\sum_{l\geq1}a^l\bm S_l$ is regular
at $\delta=0$ and the detectors transform with $(\bm S^{\mathsf T})^{-1}$. In the flavor basis, with
$\widehat{\bm S}=\mathsf T_0^{-1}(\bm S^{\mathsf T})^{-1}\mathsf T_0$,
\begin{equation}
  \widehat Z'=\widehat Z\,\widehat{\bm S}^{-1},
  \qquad
  \bm\Xi'=\bm\Xi\,\widehat{\bm S}^{-1},
  \qquad
  \widehat\Gamma'_D=\widehat{\bm S}\,\widehat\Gamma_D\,\widehat{\bm S}^{-1}
  +(\mu_D\partial_{\mu_D}\widehat{\bm S})\,\widehat{\bm S}^{-1}.
  \label{eq:scheme-change}
\end{equation}
Since $\widehat{\bm S}$ is finite as $\epsilon\to0$ at fixed $\delta\neq0$ and the factorization in
Eq.~\eqref{eq:finite-renorm} is unique, $Z_{\overline{\rm MS}}$ and $\Gamma_{\overline{\rm MS}}$ do not change. In $d$
dimensions, the derivative in Eq.~\eqref{eq:scheme-change} contains $-2\epsilon a\,\partial_a\widehat{\bm S}$, whose
contribution to $\bm\Xi'$ follows from Eqs.~\eqref{eq:Z-recursion} and \eqref{eq:Xi-recursion}. The left-hand side of
Eq.~\eqref{eq:all-order-pole} is thus common to all intersection schemes, and the changes of the two terms on the right-hand
side cancel. The $D_{\log}$ column extracted from the transformed lower-loop terms and the same $P^{(m)}$ therefore
coincides with that of the transformed generator. It is independent of $\bm S_{m+1}$, because for any matrix $\mathsf Y$ the $(i,\log)$
elements ($i=\perp,\parallel$) of $[\mathsf Y,\delta\,\bm1+\Gamma^{(0)}]$ equal $-\delta\,\mathsf Y_{i\log}$
and vanish at $\delta=0$. A different fixed-$N$ scheme, related to $\overline{\rm MS}$ by a finite renormalization $\bm U$ of
the $(q,g)$ block, changes $P(N)$ together with $\bm\Xi\to\bm U\bm\Xi$ and leaves the extracted column unchanged.

The growth rate is invariant because $\bm H'_S\cdot\bm C'=\bm H_S\cdot\bm C$, and the invariance persists after truncation
at N$^{2m}$LL. For the rescaled coefficients $\bm c=\mathsf W\bm C$, the finite renormalization becomes
$\bm c'=\widetilde{\bm S}\bm c$ with $\widetilde{\bm S}=\mathsf W\bm S\mathsf W^{-1}$, and the element $(\bm S_l)_{ji}$ enters
at order $t^{2l+w_j-w_i}$, which is at least of order $t$ for $l\geq1$. The matrix elements and source coefficients that enter
through N$^{2m}$LL in the new scheme are therefore determined by those through the same order in the original scheme and by
$\bm S_1,\ldots,\bm S_m$, whereas $\bm S_{m+1}$ starts at order $t^{2m+1}$ and does not contribute. With the normalization
$u'_\parallel=1$ on the growing branch, the two parts of Eq.~\eqref{eq:rate-source} change by
\begin{equation}
  t\lambda'=t\lambda+\frac{d}{d\ln Q}\ln\bigl(\widetilde{\bm S}\bm u\bigr)_\parallel,
  \qquad
  \ln F'=\ln F-\ln\bigl(\widetilde{\bm S}\bm u\bigr)_\parallel,
  \label{eq:scheme-cancellation}
\end{equation}
and the changes cancel in $\Lambda_S$. The N$^{2m}$LL growth rate is thus independent of the intersection scheme when
$\Gamma^{(l)}$ with $l\leq m$, the extracted element $\Gamma^{(m+1)}_{\parallel\log}$, and $\bm H_S^{(l)}$ with
$l\leq m-1$ are given in the same scheme.

The redefinition $D_{\log}\to(1+ca^m)D_{\log}$, which generalizes the one discussed below Eq.~\eqref{eq:invariants}, provides
an explicit example. It shifts $\Gamma^{(m)}_{\log\parallel}$ by $\pi c$ and $\Gamma^{(m+1)}_{i\log}$ by
$-c\,\Gamma^{(1)}_{i\log}$ for $i\in\{\perp,\parallel\}$, while the shift $-2mc\beta_0$ of $\Gamma^{(m+1)}_{\log\log}$ enters
only at N$^{2m+1}$LL. With the eigenvectors in Eq.~\eqref{eq:eigenvectors},
\begin{equation}
  \delta(t\lambda)
  =-\frac{t^{2m+1}}{2}\Bigl[\ell_{0,\parallel}u_{0,\log}\,\pi c-\ell_{0,\log}u_{0,\parallel}\,c\,\Gamma^{(1)}_{\parallel\log}\Bigr]
  =-\frac{c\,t^{2m+1}}{2}\bigl(-\lambda_0+\lambda_0\bigr)=0,
  \label{eq:scheme-example}
\end{equation}
so the changes of the $m$-loop $D_{\log}$ row and of the extracted $(m+1)$-loop $D_{\log}$ column compensate each other in the
N$^{2m}$LL growth rate.

\section{Operators with more than two color charges}

Products $X$ of more than two color-charge detectors, which describe multi-Reggeon exchange, have the tree-level scaling of
$D_B$ and may mix with $(D_q,D_g,D_B)$ at higher loop orders. As a fourth component of the generator, $X$ has the weight
$w_X=w_{\log}=0$ and no tree-level mixing with $D_{\log}$. If $X$ is degenerate with a combination of $D_\perp$ and
$D_\parallel$ on color-singlet states at $\delta=0$, the regular operator constructed in analogy to $D_{\log}$ has a
tree-level row $\Gamma^{(0)}_{Xj}$ with $j\in\{\perp,\parallel\}$. We show that $X$ leaves the N$^4$LL growth rates unchanged.

\subsection{Lowest loop orders}

Let $D_i$ mix into $X$ at $p$ loops and $X$ into $D_j$ at $p'$ loops, and let $H^{(l)}_{SX}$ be the source coefficient of $X$
at $l$ loops. If $\nu$ is the smallest number of colored partons in a color-singlet state on which $X$ has a nonzero Born
matrix element, two-parton sources give $\langle X\rangle\neq0$ only from order $a^{\nu-2}$. This implies $l\geq\nu-2$ and,
since the mixing into $D_j$ cancels poles of $\langle X\rangle$ on two partons, $p'\geq\nu-2$. The closure of the one-loop
evolution~\cite{Chang:2025zib} gives $p\geq2$, and the two-loop closure on the quark and gluon
sources~\cite{Wang:2026qdx} gives $p\geq3$ for $\nu=2$.

The bound $p\geq3$ also holds for $\nu=3$. Cubic operators are excluded by charge conjugation, signature, and color
conservation~\cite{Wang:2026qdx}. Quartic operators do not arise from $D_q$ and $D_g$ at two loops, because the symmetric
product of four color charges describes two independent soft emissions, for which the unmeasured gluon cancels between real
and virtual corrections, and the remaining commutators contain at most three color charges. They do not arise from $D_B$
if its two-loop matrix element on three-parton color-singlet states, with the iterated one-loop evolution subtracted, is
determined by the two-gluon matrix element $\mathcal B^{(2)}_{gg}$ as
\begin{equation}
  \mathcal B^{(2)}(p_0,p_1,p_2)=-\frac{1}{C_A}\sum_{r<s}\langle\bm T_r\cdot\bm T_s\rangle\,\mathcal B^{(2)}_{gg}(p_r,p_s).
  \label{eq:pair-form}
\end{equation}
The $n_f$ part has this form. In the pure-gluon part, the double-soft~\cite{Catani:1999ss} and one-loop soft
currents~\cite{Catani:2000pi} give a deviation with a single color factor. At fixed direction of one soft gluon, its
kinematic coefficient is proportional to
\begin{equation}
  \sum_{\rm cyc}(z_0-z_1)\Bigl[\tfrac1\pi\bigl(\mathcal I_{01}+\mathcal I_{10}\bigr)-\mathcal S_{01}+\mathcal F_0+\mathcal F_1\Bigr],
  \qquad
  \mathcal I_{rs}=\int d^2z\,\frac{1}{(z-z_r)(\bar z-\bar z_s)}\,\ln\frac{1+|z|^2}{|z-z_s|^2},
  \label{eq:three-parton-deviation}
\end{equation}
and its complex conjugate, where $z_r$ are the stereographic coordinates of the parton directions with the fixed gluon at
infinity and
\begin{equation}
  \mathcal F_r=\tfrac12\ln^2v_r+\mathrm{Li}_2(1-v_r),
  \qquad
  \mathcal S_{rs}=\tfrac12\ln^2v_{rs}+\mathrm{Li}_2(1-v_{rs})+\tfrac12\ln^2\frac{v_{rs}}{v_rv_s}.
\end{equation}
Here $v_{rs}$ and $v_r$ are $\sin^2(\theta/2)$ for the angles between partons $r$ and $s$ and between parton $r$ and the
fixed gluon. The deviation vanishes because $\sum_{\rm cyc}(z_0-z_1)=0$ and
\begin{equation}
  \mathcal I_{rs}+\mathcal I_{sr}=\pi\bigl(\mathcal S_{rs}-\mathcal F_r-\mathcal F_s+\zeta_2\bigr).
  \label{eq:three-parton-identity}
\end{equation}

\subsection{Growing and decaying branches}

Eliminating $X$ as in Eq.~\eqref{eq:order-perp} gives a contribution to the $(i,j)$ element at
\begin{equation}
  n=2(p+p')-2+w_j-w_i,
  \label{eq:order-X}
\end{equation}
and $H^{(l)}_{SX}$ enters at $n\geq2(p+l)$. With the bounds above, all contributions start at N$^5$LL or later except the
three-loop mixing of $D_q$ and $D_g$ into $X$ followed by tree-level mixing, $p=3$ and $p'=0$, which enters at $n=4$. The
three-loop mixing of $D_{\log}$ into $X$, where the quartic color structure $d_R^{abcd}d_A^{abcd}$ can first appear for
two-parton sources, enters at $n=5$.

The N$^4$LL contribution is contained in the $x^{-1}$ terms of $P^{(2)}$. Because $X$ and $D_{\log}$ have the same weight and
tree-level scaling, Eq.~\eqref{eq:all-order-pole} at $m=2$ becomes
\begin{equation}
  \Bigl[\Gamma^{(3)}_{\overline{\rm MS}}\big|_{qg}\Bigr]_{\delta^{-1}}
  =R_3+\sum_{b\in\{\log,X\}}\begin{pmatrix}\Gamma^{(3)}_{qb}\\\Gamma^{(3)}_{gb}\end{pmatrix}
  \bigl(\Gamma^{(0)}_{b\perp},\Gamma^{(0)}_{b\parallel}\bigr)P_\cap,
  \qquad
  \bigl(\Gamma^{(0)}_{\log\perp},\Gamma^{(0)}_{\log\parallel}\bigr)P_\cap=\pi(C_F,C_A).
  \label{eq:pole-X}
\end{equation}
On the growing branch, the left eigenvector has $\ell_{0,b}=-\lambda_0^{-1}\sum_{j}\ell_{0,j}\Gamma^{(0)}_{bj}$ with
$j\in\{\perp,\parallel\}$, and the three-loop elements change the eigenvalue by
\begin{equation}
  \delta(t\lambda)=-\frac{t^5}{2}\sum_b\ell_{0,b}\,\Gamma^{(3)}_{\parallel b}
  =\frac{t^5}{2\lambda_0}\sum_{j}\ell_{0,j}\sum_{b}\Gamma^{(3)}_{\parallel b}\Gamma^{(0)}_{bj}.
  \label{eq:rate-X}
\end{equation}
Both equations depend on the three-loop elements only through the same sum over $b$. The $x^{-1}$ terms of $P^{(2)}$ satisfy
the two constraints from multiplication with $(C_A,-C_F)^T$, so this sum is proportional to $(C_F,C_A)$, and the $D_{\log}$
column extracted from Eq.~\eqref{eq:pole} includes the contribution of $X$. The N$^4$LL rate is therefore unchanged on the
growing branch and, with $\lambda_0\to-\lambda_0$, on the decaying branch. At N$^{2m}$LL with $m\geq3$, operators that mix
through $m$ loops belong to the $m$-loop generator, and the $(m+1)$-loop elements enter through the corresponding sum, which
$P^{(m)}$ determines.

\subsection{Slow branch}

On the slow branch, the leading eigenvalue vanishes, and $X$ adds a solution whose rate also starts at order $a$ and which
enters Eq.~\eqref{eq:three-branch} with its own normalization. Solving the $D_{\log}$ and $D_\parallel$ components of
Eq.~\eqref{eq:growth} for $C_\parallel$ and $C_{\log}$ leaves, for $p=3$ and $p'=0$,
\begin{equation}
  \frac{d}{d\ln Q}\begin{pmatrix}C_\perp\\C_X\end{pmatrix}
  =\begin{pmatrix}
    a\Lambda^\perp_1+\mathcal O(a^2) & -\Gamma^{(0)}_{X\perp}+\mathcal O(a)\\
    -a^3K\,\Gamma^{(3)}_{qX}+\mathcal O(a^4) & -a\,\Gamma^{(1)}_{XX}+\mathcal O(a^2)
  \end{pmatrix}
  \begin{pmatrix}C_\perp\\C_X\end{pmatrix},
  \qquad
  K=\frac{C_A^2+C_F^2}{C_A},
  \label{eq:slow-X}
\end{equation}
where $\Lambda^\perp_1=-8C_Aa_1^\perp$, and only $\Gamma^{(3)}_{qX}$ appears because $C_q$ is the only flavor component of
order one. Eliminating $C_X=\mathcal O(a^2)\,C_\perp$ changes the rate at the order of $a_3^\perp$,
\begin{equation}
  \delta\Lambda_I^\perp=a^2\,\frac{K\,\Gamma^{(3)}_{qX}\Gamma^{(0)}_{X\perp}}{\Lambda^\perp_1-4\beta_0+\Gamma^{(1)}_{XX}}
  +\mathcal O(a^3).
  \label{eq:slow-shift}
\end{equation}
The $q$ row of Eq.~\eqref{eq:pole-X} multiplied by $(C_A,-C_F)^T$ contains only the product in the numerator, and the
$x^{-1}$ terms of $P^{(2)}$ require
\begin{equation}
  \Gamma^{(3)}_{qX}\Gamma^{(0)}_{X\perp}=0,
  \label{eq:slow-constraint}
\end{equation}
so the shift vanishes at order $a^2$. If several operators $X$ with different one-loop evolution are present, $P^{(2)}$
constrains only the sum of these products, and the result requires each of them to vanish. All other mixing changes
$\Lambda_I^\perp$ at order $a^{p+p'-1}$ for $j\in\{\perp,\log\}$ and $a^{p+p'}$ for $j=\parallel$, and $H^{(l)}_{SX}$ changes
$\langle n\rangle_S$ at relative order $a^{p+l-1}$. These contributions start at order $a^3$ in $\Lambda_I^\perp$ and $a^2$ in
$r^\perp$, beyond N$^4$LL.

\section{Coefficients of the growth rates}

The lower-order growth-rate coefficients $a_1$, $a_2^S$, and $a_3^S$, the ratio coefficients $r_1$ and $r_2$, the
one- and two-loop $D_{\log}$ columns $(\Gamma^{(1)}_{q\log},\Gamma^{(1)}_{g\log})^T$ and $(\Gamma^{(2)}_{q\log},\Gamma^{(2)}_{g\log})^T$, and the $D_{\log}$ components
$d_q^\cap$ and $d_g^\cap$ of the one-loop source coefficients are given in Ref.~\cite{Wang:2026qdx}, with the coefficients through NNLL also
obtained in
Refs.~\cite{Mueller:1982cq,Mueller:1983cq,Dokshitzer:1991wu,Dremin:1994bj,Capella:1999ms,Vogt:2011jv,Kom:2012hd}.
Here we collect the new N$^4$LL results.

At N$^4$LL, the growth-rate coefficients for the scalar source and the quark current are
\begin{align}
  a_4^\phi={}&-\frac{194439767}{42467328}+\frac{24497}{9216}\zeta_2+\frac{275}{384}\zeta_3-\frac{127}{128}\zeta_4
  \nonumber\\
  &+r_f\Bigl[\frac{5655949+3942672r_C+1585152r_C^2-718848r_C^3}{5308416}
  -\frac{1007+312r_C+544r_C^2-288r_C^3}{2304}\zeta_2
  \nonumber\\
  &\qquad+\frac{1-34r_C+24r_C^2-16r_C^3}{192}\zeta_3\Bigr]
  \nonumber\\
  &+r_f^2\Bigl[-\frac{253885+788960r_C-291312r_C^2-442368r_C^3}{5308416}+\frac{57+160r_C^2-192r_C^3}{2304}\zeta_2\Bigr]
  \nonumber\\
  &-r_f^3\,\frac{827-10288r_C+7248r_C^2-768r_C^3}{1327104}
  +r_f^4\,\frac{25+192r_C+4320r_C^2-23552r_C^3+26880r_C^4}{2654208},
  \\
  a_4^I={}&-\frac{172535959+34062336r_C-47443968r_C^2}{42467328}+\frac{30305+2640r_C-9504r_C^2}{9216}\zeta_2
  \nonumber\\
  &+\frac{407-396r_C+264r_C^2}{384}\zeta_3-\frac{127}{128}\zeta_4
  \nonumber\\
  &+r_f\Bigl[\frac{7342421+2876832r_C-1926144r_C^2-718848r_C^3}{5308416}
  -\frac{1535+960r_C-944r_C^2-288r_C^3}{2304}\zeta_2
  \nonumber\\
  &\qquad-\frac{11-2r_C+16r_C^3}{192}\zeta_3\Bigr]
  \nonumber\\
  &+r_f^2\Bigl[-\frac{978061+931328r_C-1498608r_C^2-442368r_C^3}{5308416}
  +\frac{105+96r_C-32r_C^2-192r_C^3}{2304}\zeta_2\Bigr]
  \nonumber\\
  &+r_f^3\,\frac{13533+41056r_C-9936r_C^2-97792r_C^3}{1327104}
  -r_f^4\,\frac{45+1024r_C+2144r_C^2-4096r_C^3-8960r_C^4}{884736},
\end{align}
and the $\gamma_0^3$ coefficient of the gluon-to-quark multiplicity ratio is
\begin{align}
  r_3={}&\frac{14327-19008r_C+22464r_C^2}{27648}+\frac{7+9r_C-18r_C^2}{24}\zeta_2+\frac{1-3r_C+2r_C^2}{4}\zeta_3
  \nonumber\\
  &+r_f\Bigl[\frac{11779-17966r_C-3456r_C^2}{27648}-\frac{3-4r_C}{12}\zeta_2\Bigr]
  -r_f^2\,\frac{203+123r_C-360r_C^2}{3456}+r_f^3\,\frac{15+34r_C-48r_C^2-160r_C^3}{6912}.
\end{align}
On the slow branch,
\begin{equation}
  \Lambda_I^\perp=-\gamma_0^2\bigl(a_1^\perp+a_3^\perp\gamma_0^2\bigr)+\mathcal O(\alpha_s^3),
  \qquad
  r^\perp=r_2^\perp\gamma_0^2+\mathcal O(\alpha_s^2),
  \label{eq:slow}
\end{equation}
with $a_1^\perp=r_Cr_f/3$, $r_2^\perp=-r_f^2(1-2r_C)/18$, and
\begin{equation}
  a_3^\perp=r_C(1-2r_C)\,\frac{13-12\zeta_2+8\zeta_3}{32}+r_fr_C\Bigl[\frac{9+8r_C}{24}+\frac{1-2r_C}{6}\zeta_2\Bigr]
  -r_f^2r_C\,\frac{7-10r_C}{54}+r_f^3r_C\,\frac{(1-r_C)(1-2r_C)}{54}.
\end{equation}

The $D_{\log}$ components of the one-loop source coefficients, $H^{(1)}_{I\log}=\pi d_q^\cap$ and $H^{(1)}_{\phi\log}=\pi d_g^\cap$, from
Ref.~\cite{Wang:2026qdx} enter the $t^5$ coefficient of $\Lambda_S$ through
\begin{equation}
  \frac{\partial[\Lambda_I]_{t^5}}{\partial(\pi d_q^\cap)}=\frac{3\beta_0\sqrt{8C_A}}{\pi C_F},
  \qquad
  \frac{\partial[\Lambda_\phi]_{t^5}}{\partial(\pi d_g^\cap)}=\frac{3\beta_0\sqrt{8C_A}}{\pi C_A}.
\end{equation}
With $\Gamma^{(2)}_{\log\parallel}$ from Ref.~\cite{Wang:2026qdx} and $L_\kappa=\gamma_E+\ln\pi$, the three-loop
$D_{\log}$ column in the $(D_q,D_g)$ basis is
\begin{align}
  \Gamma^{(3)}_{q\log}={}&n_f\Bigl\{\frac{1}{\pi}\Bigl[C_A\Bigl(\frac{5032}{9}-\frac{2144}{9}\zeta_3+\frac{15104}{27}L_\kappa
  +\frac{248}{9}L_\kappa^2+\frac{16}{9}L_\kappa^3\Bigr)+C_F\Bigl(128\zeta_3-\frac{424}{3}\Bigr)\Bigr]
  \nonumber\\
  &\qquad-\pi\Bigl[C_A\Bigl(\frac{148}{9}+\frac{136}{9}L_\kappa\Bigr)+\frac{128}{9}C_F\Bigr]\Bigr\}
  \nonumber\\
  &+n_f^2\Bigl[\frac{112}{27}\pi-\frac{1}{\pi}\Bigl(\frac{1312}{27}+\frac{608}{27}L_\kappa\Bigr)\Bigr],
  \\
  \Gamma^{(3)}_{g\log}={}&C_A^2\Bigl\{\frac{1}{\pi}\Bigl[-\frac{427504}{81}+\frac{9664}{3}\zeta_3
  -\Bigl(\frac{73748}{27}-512\zeta_3\Bigr)L_\kappa-60L_\kappa^2-\frac{20}{3}L_\kappa^3\Bigr]
  +\Bigl(\frac{7916}{27}+\frac{362}{3}L_\kappa\Bigr)\pi+\frac{302}{45}\pi^3\Bigr\}
  \nonumber\\
  &+n_f\Bigl\{\frac{1}{\pi}\Bigl[C_A\Bigl(-\frac{692}{27}-\frac{2560}{9}\zeta_3+\frac{2656}{27}L_\kappa-\frac{16}{3}L_\kappa^2
  +\frac{8}{9}L_\kappa^3\Bigr)+C_F\Bigl(\frac{65044}{81}-\frac{608}{3}\zeta_3+\frac{4720}{27}L_\kappa\Bigr)\Bigr]
  \nonumber\\
  &\qquad-\pi\Bigl[C_A\Bigl(\frac{80}{9}+\frac{68}{9}L_\kappa\Bigr)+\frac{352}{9}C_F\Bigr]\Bigr\}
  \nonumber\\
  &+n_f^2\Bigl[\frac{1}{\pi}\Bigl(\frac{208}{9}+\frac{16}{3}L_\kappa+\frac{16}{9}L_\kappa^2\Bigr)-\frac{16}{9}\pi\Bigr].
\end{align}

\section{Checks}

The term $(\bm\Xi_1)_{qg,B}\,\widehat\Gamma^{(2)}|_{B,qg}$ in Eq.~\eqref{eq:msbar-a3} also contributes
$8\Gamma^{(2)}_{\log\log}(C_F,C_A)$ to the gluon row of the $\delta^{-2}$ pole, so its agreement with the $x^{-1}\ln x$
terms of $P^{(2)}$ tests $\Gamma^{(2)}_{\log\log}$. The growth rates are identical across the detector bases of
Ref.~\cite{Wang:2026qdx} and remain invariant under general one- and two-loop finite renormalizations. Direct numerical
integration of Eq.~\eqref{eq:growth} with two-loop running reproduces the closed-form growth rates and ratios on all
three branches through N$^4$LL.

On the slow branch, the leading term arises from $g\to q\bar q$ and matches the leading-order splitting functions,
$-a_1^\perp\gamma_0^2=2[P_{qq}-r_CP_{qg}]_{N=1}$, while $r_2^\perp$ and the N$^3$LL difference between $\Lambda_I$
and $\Lambda_\phi$ both agree with the results determined from the $\overline{\rm MS}$ coefficient functions
alone~\cite{Kom:2012hd}. For the $\mathcal N=1$ super Yang--Mills color factors $r_C=r_f=1$, the ratio coefficients
simplify to $r_1=0$, $r_2=-\frac18$, and $r_3=\frac{9}{32}$, where $r_2$ again reproduces Ref.~\cite{Kom:2012hd} and
the $\zeta_2$ and $\zeta_3$ terms cancel in $r_3$.

\section{Comparison with data}

Table~\ref{tab:variants} repeats the fits of Fig.~\ref{fig:data} at N$^3$LL and N$^4$LL for variations of the data
at $\mu=Q$. To subtract $b\bar b$ events, we multiply the Born $b\bar b$ fraction in $\gamma/Z$
exchange by the OPAL measurement
$\langle n_{\rm ch}\rangle_{b\bar b}-\langle n_{\rm ch}\rangle_{\rm light}=3.45\pm0.51$~\cite{OPAL:2002liy}. On the
growing branch alone, the improvement in $\chi^2$ at $\alpha_s(m_Z)=0.118$ from N$^3$LL to N$^4$LL is driven mainly by
the points below $20\,$GeV. Subtracting $b\bar b$ raises the fitted $\alpha_s(m_Z)$ at N$^4$LL by $0.010$ through the
three $Z$-pole points, where the $b\bar b$ fraction is largest, and shifts it by $-0.0015$ when those points are
excluded. At fixed $\alpha_s(m_Z)=0.118$, $n_\perp$ differs from zero by $2.8$ to $4.6$ standard deviations at N$^3$LL
across the variants in Table~\ref{tab:variants}, while remaining consistent with zero at N$^4$LL. Leaving subleading
branches free together with $\alpha_s(m_Z)$ introduces strong parameter degeneracies that weaken or remove the
constraint on $\alpha_s(m_Z)$.

\begin{table}[h]
  \caption{Fits of $\langle n_{\rm ch}\rangle$ in $e^+e^-$ annihilation at N$^3$LL and N$^4$LL for variations of the
  data. For each order, $\chi^2$ is evaluated on the growing branch alone at $\alpha_s(m_Z)=0.118$, followed by the fitted
  $\alpha_s(m_Z)$ with the $\Delta\chi^2=1$ interval, and $n_\perp$ is the slow-branch contribution, in charged particles at
  $m_Z$, when it is fitted together with $n_+$ at $\alpha_s(m_Z)=0.118$. All fits use $n_f=5$, $\mu=Q$, and two-loop
  running.}
  \label{tab:variants}
  \begin{ruledtabular}
    \begin{tabular}{lcccccc}
      & \multicolumn{3}{c}{N$^3$LL} & \multicolumn{3}{c}{N$^4$LL}\\
      Data (points) & $\chi^2$ & $\alpha_s(m_Z)$ & $n_\perp$ & $\chi^2$ & $\alpha_s(m_Z)$ & $n_\perp$\\
      \hline
      All (25) & $36.6$ & $0.1035^{+0.0029}_{-0.0031}$ & $0.78\pm0.17$
        & $15.9$ & $0.1220^{+0.0059}_{-0.0056}$ & $-0.15\pm0.18$\\
      Above $20\,$GeV (23) & $23.2$ & $0.1050^{+0.0043}_{-0.0044}$ & $0.87\pm0.31$
        & $15.4$ & $0.1205^{+0.0076}_{-0.0066}$ & $-0.18\pm0.33$\\
      Without $Z$ pole (22) & $31.2$ & $0.1035^{+0.0032}_{-0.0034}$ & $0.74\pm0.18$
        & $14.5$ & $0.1240^{+0.0079}_{-0.0067}$ & $-0.16\pm0.18$\\
      $b\bar b$ subtracted (25) & $36.9$ & $0.1060^{+0.0032}_{-0.0030}$ & $0.71\pm0.17$
        & $23.0$ & $0.1315^{+0.0095}_{-0.0076}$ & $-0.19\pm0.18$\\
      $b\bar b$ subtracted, without $Z$ pole (22) & $35.1$ & $0.1020^{+0.0036}_{-0.0031}$ & $0.81\pm0.18$
        & $15.0$ & $0.1225^{+0.0079}_{-0.0069}$ & $-0.07\pm0.18$\\
    \end{tabular}
  \end{ruledtabular}
\end{table}

\begin{figure}[h]
  \centering
  \includegraphics[width=0.5\textwidth]{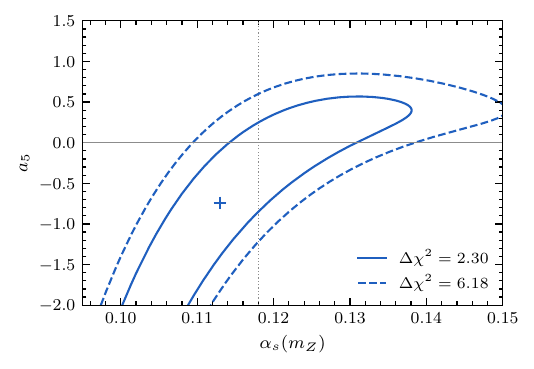}
  \caption{$\Delta\chi^2$ contours, relative to the minimum (cross), of the fit
  of the growing branch at N$^4$LL with an additional term $-a_5\gamma_0^6$, to the data of Fig.~\ref{fig:data}.
  The dotted line marks $\alpha_s(m_Z)=0.118$. The fit uses $n_f=5$, $\mu=Q$, and two-loop
  running.}
  \label{fig:a5}
\end{figure}

Figure~\ref{fig:a5} shows the fit contours when an unknown even-parity N$^5$LL term $-a_5\gamma_0^6$ is added to the
N$^4$LL growing-branch rate. The data bound $a_5$ from above, $a_5<0.56$ in the joint $68\%$ region, but not from below,
since a smaller coupling compensates a negative $a_5$.

\end{document}